\documentclass[aps,prx,reprint,onecolumn,11pt,amsmath,amssymb,floatfix,showkeys]{revtex4-2}
\usepackage[T1]{fontenc}
\usepackage[utf8]{inputenc}
\usepackage{lmodern}
\input{glyphtounicode}
\usepackage{graphicx}
\usepackage[hidelinks,hypertexnames=false]{hyperref}
\hypersetup{pdfauthor={Chung-I Chou},pdftitle={Is AI Opening New Paths for Scientific Exploration? Preliminary Evidence from Mathematics and Physics Papers}}
\begin{document}

\title{Is AI Opening New Paths for Scientific Exploration? Preliminary Evidence from Mathematics and Physics Papers}

\author{Chung-I Chou}

\affiliation{Department of Optoelectric Physics, Chinese Culture University, Taipei, Taiwan}

\begin{abstract}

Can artificial intelligence (AI) enable researchers to pursue scientific exploration that was previously difficult to undertake? We examine everyday mathematics and physics papers for early signs of changing research practices. We combine arXiv bibliographic statistics dating to 1991, annual full-text samples for 2017--2026, monthly samples for 2026, and enlarged October samples of 4,448 mathematics papers and 5,151 physics papers. Using the OpenAI Codex AI Agent for semantic classification of full texts, we identify explicitly reported tools and research uses. Mathematics changed rapidly in the second half of 2026: its September paper count exceeded twice the count for the same month a year earlier. In the monthly samples, reported generative AI use rose from 1.7\% in January to 30.4\% in September in mathematics, compared with 4.5\% to 13.4\% in physics. The mathematics proportion exceeded that in physics from June onward, with the gap subsequently widening. In the enlarged October mathematics sample, 26.7\% of papers explicitly reported AI assistance with exploration or argument development, and 21.2\% reported content checking. These use categories encompass conventional and generative AI and can overlap. Exploration was particularly prominent in combinatorics. The exploration proportion in quantum physics was 25.2\%, close to that in mathematics overall; more than 90\% of its positive exploration cases were primarily theoretical studies. Materials science emphasized numerical solving and simulation, at 28.6\%. Similarities across disciplines and differences within them suggest that research tasks and problem characteristics may help explain patterns of AI use. These findings provide preliminary evidence consistent with AI opening new paths for mathematical exploration, potentially through everyday attempts to test ideas, search for relationships, and develop arguments along task-dependent routes. The study provides an early snapshot of explicitly reported AI use in particular samples and retrieved manuscript versions; semantic judgments at category boundaries may vary with the model and reasoning settings. Future work could assess classification validity through human review of a subset of papers and follow research processes to examine how the tools expand exploration, deepen understanding, and improve research quality.

\end{abstract}


\maketitle

\section{Introduction}

\subsection{Recent developments in AI-assisted scientific research}

Since September 2026, reported advances in AI-assisted research have addressed major mathematical problems. On September 4, Anthropic announced that a multi-agent Claude workflow had completed a Lean formalization of Fermat's last theorem in eleven days, converting a complex existing proof into a form that can be checked computationally, step by step \cite{ref01}. On September 8, OpenAI claimed that an internal system had produced a solution to the Navier--Stokes existence and smoothness Millennium Prize Problem, releasing both the argument and a Lean formalization \cite{ref02}. The activities described in these announcements reach into central aspects of mathematical research, including developing arguments and checking long proofs.

Results released in October further illustrated the scale of AI participation in mathematics. OpenAI released a collection of mathematical results on October 6; as of October 18, 2026, its official catalog listed 719 research manuscripts organized into 372 families of results \cite{ref03,ref04}. A Google DeepMind paper published in Science on October 8 reported that AlphaProof Nexus had solved 9 of 353 open Erd\H{o}s problems and 44 of 492 OEIS conjectures tested. The system generated candidate proofs with a model and used Lean to check individual steps \cite{ref05}. Large collections of manuscripts are emerging, while candidate proofs obtained through automated search can be checked by formal systems. Understanding how AI participates in mathematical exploration has therefore become a pressing research question.

New applications have also appeared in physics. An Anthropic announcement on October 16 and a related preprint described the use of language models to propose quantum circuit designs, with an independent evaluation program checking the designs and providing feedback. Seven of eight tasks reduced both Toffoli gate counts and qubit counts; the remaining task improved resource trade-offs for modular inversion \cite{ref06,ref07}. From mathematical arguments to quantum algorithms, these results illustrate AI participation in specific research activities.

\subsection{Intense discussion in the mathematics community}

These developments have prompted sustained and intense discussion in the mathematics community since September. A central concern is how research results become mathematical knowledge that can be understood and built upon: whether new answers yield intelligible methods, how researchers check and assimilate arguments, and how students learn to formulate their own questions. A September 11 statement by Math and AI emphasized conceptual understanding, the accumulation of methods, and the development of future researchers. It strongly criticized corporate demonstrations of AI capability through problem solving while acknowledging that AI could advance mathematical research and understanding \cite{ref08}.

Recommendations issued by the Advisory Group on Mathematics and Artificial Intelligence (AGMAI) on September 29 emphasized human understanding of arguments, openness of research workflows, and access to tools when results are released. Its October 6 statement further emphasized mathematicians' freedom to formulate questions and develop methods \cite{ref09,ref10}. The Communications Working Group of the Association for Human Mathematics (AHM) expressed stronger criticism of the scholarly value and ethics of particular release practices \cite{ref11}. These discussions raise a common question: as AI produces research results more rapidly, how can researchers understand, check, and assimilate them to develop subsequent research?

Verification has also become a concern for developers of research tools. When Google introduced Deep Review on October 14, it identified the gap between technical content generation and verification capabilities as a motivation for development. It reported that the predecessor system had provided feedback before submission on more than 16,000 manuscripts, through voluntary author participation \cite{ref12}. AI systems are being used both to generate research content and to assist with checking. Their uses in everyday research therefore warrant closer examination.

\subsection{Inspiration from the jungle and airplane analogy}

Among these discussions, an essay published by Christian Szegedy on October 3 particularly inspired this study \cite{ref13}. He compared mathematical research to exploring unknown jungles and mountains, and recent AI tools to airplanes that are still improving rapidly. As the tools mature, the range researchers can explore, the scales at which they examine problems, and the organization of research may change. He further envisaged AI proposing conjectures, constructing theories, and explaining results, with falling costs reshaping how mathematical work is organized and evaluated.

This prospect of changing research practices led us to examine everyday research. If new tools allow researchers to try different routes, compare candidate ideas, or check tentative arguments, both their approaches to problems and the directions they can pursue may change. Which activities first incorporate AI? How do uses differ across mathematical subfields? What similarities and differences arise in physics? These questions guide our search for signs of future change in research activities already taking place.

\subsection{From prominent results to everyday research}

Existing studies provide empirical foundations for these questions. Gao and Wang analyzed applications across disciplines in terms of the fit between AI capabilities and scientific tasks. They also noted that their data, which extend to 2019, do not cover new opportunities arising from foundation models \cite{ref14}. Kusumegi et al. studied the association between large language models and scientific production, suggesting that writing may have been the main mechanism during their observation period. They called for tracking whether new reasoning and deep-research tools alter that mechanism \cite{ref15}. Recent uses of AI for exploration and checking are therefore particularly relevant.

Recent bibliographic research offers a further starting point. Nee, Zhong, and Ni tracked output through August 2026 and observed anomalous growth in mathematics. They called for linking AI-use disclosures in manuscripts to research tasks and validation records \cite{ref16}. Their observations provide a foundation for this study: changes in output are already visible, and we seek to examine full texts to identify the research activities involved.

The author has previously applied statistical-physics perspectives to interdisciplinary problems, including housing markets and political districting \cite{ref17,ref18}. Building on this experience, we move from macroscopic trends toward microscopic, individual research activities to examine how AI participates in mathematics and physics, and where opportunities for new forms of exploration may arise.

We ask whether AI is already being used for exploratory work in ordinary mathematical research, and whether its uses differ with research tasks and problem characteristics. Disclosures of tools and uses in public manuscripts offer a way to observe these activities. We focus on mathematics and compare it with physics and their respective subfields, seeking early signs that AI may be opening new paths for exploration.

\section{Data sources and analytical approach}

In autumn 2026, prominent results from AI-assisted mathematical research and discussions within the community have appeared in rapid succession, making it timely to track tool use in everyday research alongside these developments. This study provides a recent snapshot during this period of rapid change, establishing an early baseline for subsequent comparisons of research activities and tool uses. The 2026 cumulative bibliographic count is taken through October 15, and the enlarged October samples use that date as the upper limit for first submission; the research announcements and community discussions in the Introduction are updated through October 18.

This study uses long-term arXiv paper-count statistics and the full texts of mathematics and physics papers \cite{ref19}. Aggregate records extend back to 1991. The full-text analysis comprises annual cohorts for 2017--2026, monthly samples for 2026, and enlarged October samples. We use OpenAI Codex to identify tools and their reported uses, progressing from changes in aggregate paper counts to specific research activities. Appendix A describes the data sources and sampling procedures.

Stage 1 examines more than three decades of paper counts, considering overall volume, disciplinary composition, and changes around the COVID-19 pandemic. It then asks how these activities have changed during the development of generative AI.

Stage 2 focuses on 2017--2026, following the development of generative AI. We first compare disciplinary paper counts, then group papers by their original submission year and analyze AI use disclosed in the versions actually retrieved. This allows comparison of earlier cohorts with recent samples.

Stage 3 narrows the analysis to individual months of 2026. We first compare paper counts with the corresponding period a year earlier, then examine changes in AI use. Moving from differences between disciplines to subfield and task distributions, we ask which research activities account for the additional reports of use.

Stage 4 uses the larger October samples to compare exploration and checking across subfields, paying particular attention to similarities between quantum physics and mathematics and to the different emphasis in materials research. These comparisons identify papers for closer reading and help locate possible new paths for exploration.

We record AI use explicitly reported in successfully retrieved full texts. At each analytical level, the denominator includes all successfully retrieved texts at that level, including cases classified as indeterminate. AI in the broad sense includes conventional machine learning and generative tools; generative AI use is also recorded separately. Research-use indicators cover this broad category of AI, and a paper may receive multiple task labels. We present the four stages before considering how the observations relate to possible changes in research practices.

Tool indicators distinguish AI-related mentions, actual AI use in the reported study, generative AI use, and agent-based tool use. The category ``mathematical exploration or argument development'' records explicit AI assistance with mathematical ideas, exploration, or arguments, including mathematical work within physics papers. ``Content checking'' records the checking of existing calculations, formulas, or content. Classification requires identifying the specific activity described; a case is classified as indeterminate when the available information does not establish a use.

Classification relies on an agent's semantic assessment of the full-text context. Keywords can help locate relevant passages, but the final classification depends on whether the description supports a particular use. Judgments at semantic category boundaries may vary with the model, reasoning settings, and repeated execution. Appendix A4 describes the main workflow and the treatment of the three possible classification outcomes.

\section{From aggregate trends to individual research activities: A multiscale view of AI participation}

\subsection{Stage 1 The arXiv landscape over more than three decades}

Long-term changes in research output provide a starting point for understanding AI participation in science. Combining arXiv submission records with other bibliographic data, Agarwal discussed slower growth during the pandemic, subsequent recovery, and acceleration after the public release of ChatGPT, alongside differences across disciplines \cite{ref20}. This work motivates a closer look at how mathematics and physics differ within long-term changes in paper counts.

We used the OpenAI Codex AI agent to retrieve more than three million bibliographic records through the arXiv application programming interface (API), with Codex also assisting in field processing and statistical aggregation \cite{ref21}. This stage constructs an aggregate picture from bibliographic months and classifications, checking long-term totals against archived official arXiv monthly submission statistics \cite{ref19}. Later stages examine full texts to identify specific research uses of AI. Bibliographic data describe the scale of research activity; full texts reveal the work for which AI is reported to have been used.

Figure 1 traces paper counts back to 1991. Grouped by identifier year, the total across arXiv increased from 30,587 papers in 2000 and 70,125 in 2010 to 284,486 in 2025. Disciplinary breakdowns now cover the full period, allowing us to examine both total volume and disciplinary composition. The 1991 data cover July--December only. The full-year 2026 value is extrapolated from the cumulative count through October 15 in proportion to elapsed days and is marked separately from observed complete-year values.

\setcounter{figure}{0}

\begin{figure}[htbp]

\centering

\includegraphics[width=\linewidth,height=.66\textheight,keepaspectratio]{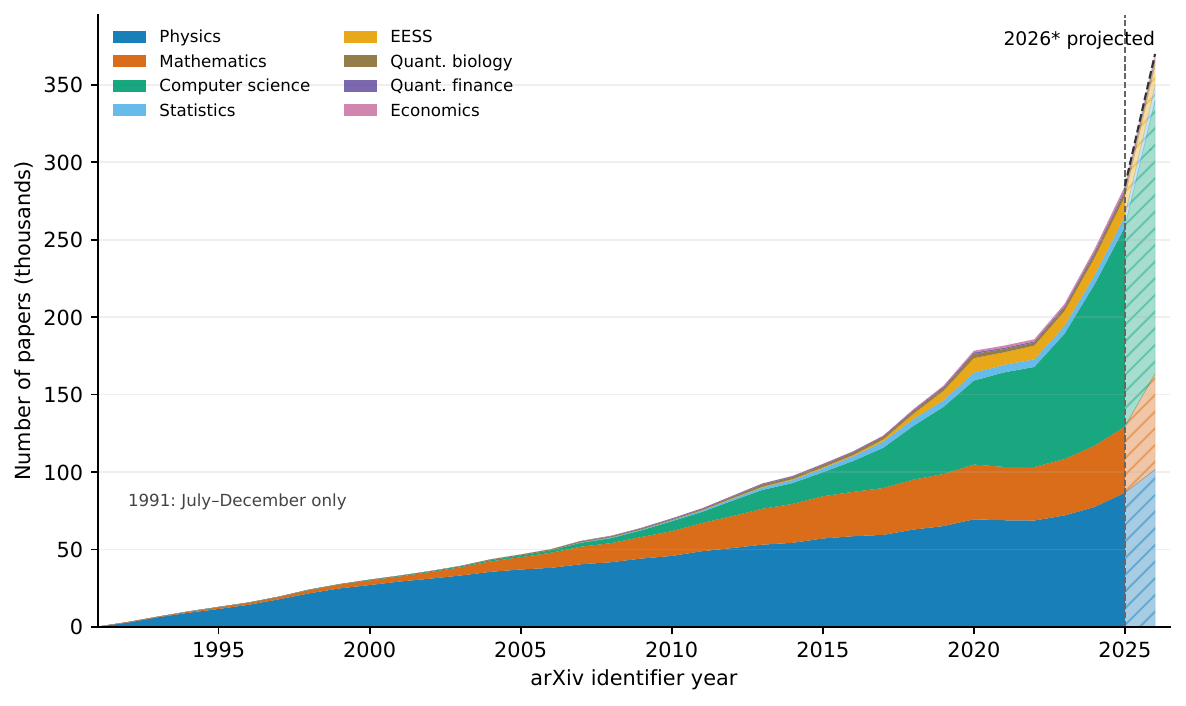}

\caption{arXiv paper counts by identifier year and current primary disciplinary group. The eight groups are shown using observed bibliographic counts for 1991--2025; 1991 covers July--December only. The hatched 2026 portion is a separate full-year estimate obtained by multiplying the cumulative count through October 15 by 365/288.}

\label{fig:fig01}

\end{figure}

Changes around the pandemic are particularly notable within this long-term growth. The total increased from 155,866 papers in 2019 to 178,329 in 2020. Annual growth then slowed to approximately 2\% in 2021 and 2022 before returning to 12.3--17.0\% in 2023--2025. This pattern of slowing followed by acceleration is consistent with Agarwal's discussion of the pandemic, recovery, and subsequent acceleration \cite{ref20}. It raises a more specific question: how have mathematics and physics research activities changed during the development of generative AI?

To address this question, we narrow the observation window to 2017--2026. This decade spans several important milestones: the public release of the Transformer paper in June 2017, the first GPT model in June 2018, and the GPT-3 paper in May 2020 \cite{ref22,ref23,ref24}; ChatGPT's public conversational service on November 30, 2022, and the release of Gemini in December 2023 \cite{ref25,ref26}; and the research preview of Claude Code in February 2025, followed by the release of the Codex cloud coding agent in May, extending workflows to operations on code and files \cite{ref27,ref28}.

The decade thus encompasses the development of a new generation of language models, public access to conversational services, and the emergence of agent tools. We next compare disciplinary paper counts and shares, then group papers by original submission year and examine AI-use reports in the versions actually retrieved. This takes the analysis from aggregate trends toward individual studies.

\subsection{Stage 2 A decade of AI use from gradual growth to a recent rise}

As major developments in generative AI fall within this decade, how do mathematics and physics papers report using these tools? We focus on 2017--2026, first examining disciplinary paper counts and then comparing reports of AI use in full texts. The most striking annual contrast is between the relatively low proportions in earlier cohorts and the substantially higher proportions in recent samples.

For each year and discipline, we selected 1,000 papers. Samples for 2017--2025 followed a predefined procedure for selecting PDF packages. For 2026, we selected 100 papers per month from January through October, again totaling 1,000 per discipline. Papers were grouped by original submission year and classified using the PDF versions actually retrieved. Appendix A gives the detailed sampling procedure.

OpenAI Codex read full texts to distinguish background or literature mentions of AI from explicit reports of actual use. It then identified generative AI and agent tools, as well as the research activities involving AI. The broad AI category includes conventional machine learning, while generative tools are recorded separately; indicators can overlap. Each proportion uses all 1,000 successfully retrieved papers for that year as the denominator, including indeterminate cases. Section II defines the main categories and semantic assessment principles, and Appendix A describes sampling.

Paper counts and disciplinary shares followed different trajectories over the decade. Between 2017 and 2025, computer science increased from 21.0\% to 45.3\% of the arXiv total. Mathematics increased from 30,240 to 42,670 papers, while its share declined from 24.5\% to 15.0\% (Fig. 2). Across all disciplines, the cumulative count through October 15, 2026, was 291,827. The extrapolated full-year total shown at the end of the plot is approximately 369,850.

\setcounter{figure}{1}

\begin{figure}[htbp]

\centering

\includegraphics[width=\linewidth,height=.66\textheight,keepaspectratio]{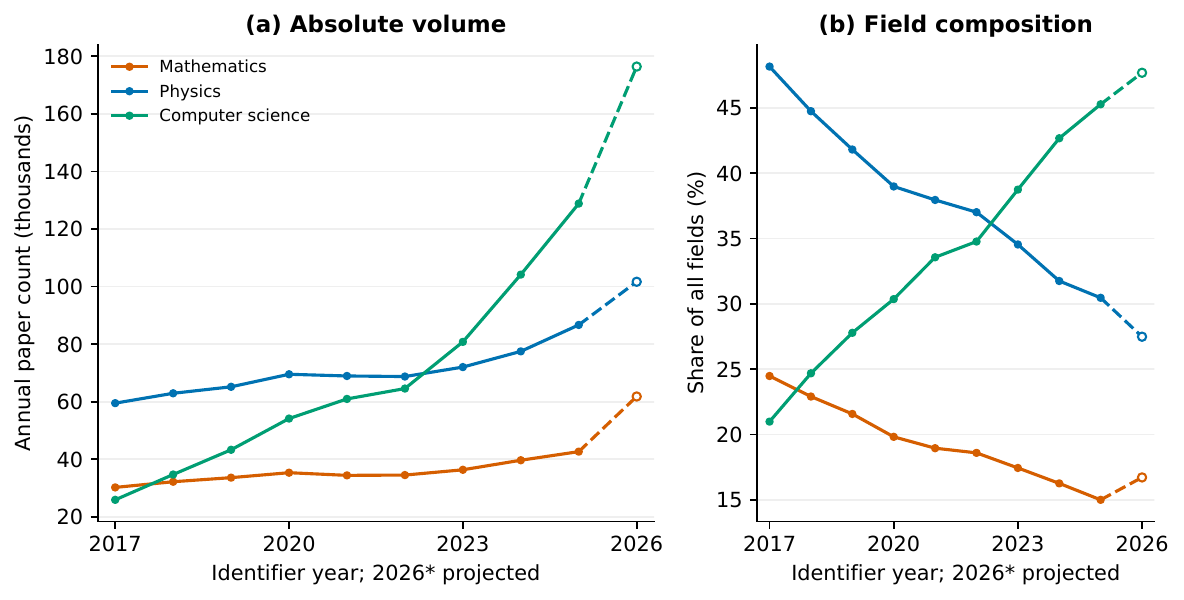}

\caption{Paper counts by identifier year during 2017--2026. (a) Mathematics, physics, and computer science counts. (b) Shares of the arXiv total. Dashed lines and open symbols in 2026 indicate full-year extrapolations from cumulative counts through October 15; years through 2025 are complete.}

\label{fig:fig02}

\end{figure}

Reports of AI use in the annual cohorts show a marked change in recent samples. From 2017 to 2025, the proportion classified positive for actual AI use increased from 0.9\% to 4.8\% in mathematics and from 1.7\% to 11.2\% in physics (Fig. 3). In the versions retrieved, broad AI use was generally more common in physics across annual cohorts. Reports of generative AI use remained less frequent during this period; in the 2025 samples, they accounted for 1.1\% in mathematics and 2.6\% in physics.

\setcounter{figure}{2}

\begin{figure}[htbp]

\centering

\includegraphics[width=\linewidth,height=.66\textheight,keepaspectratio]{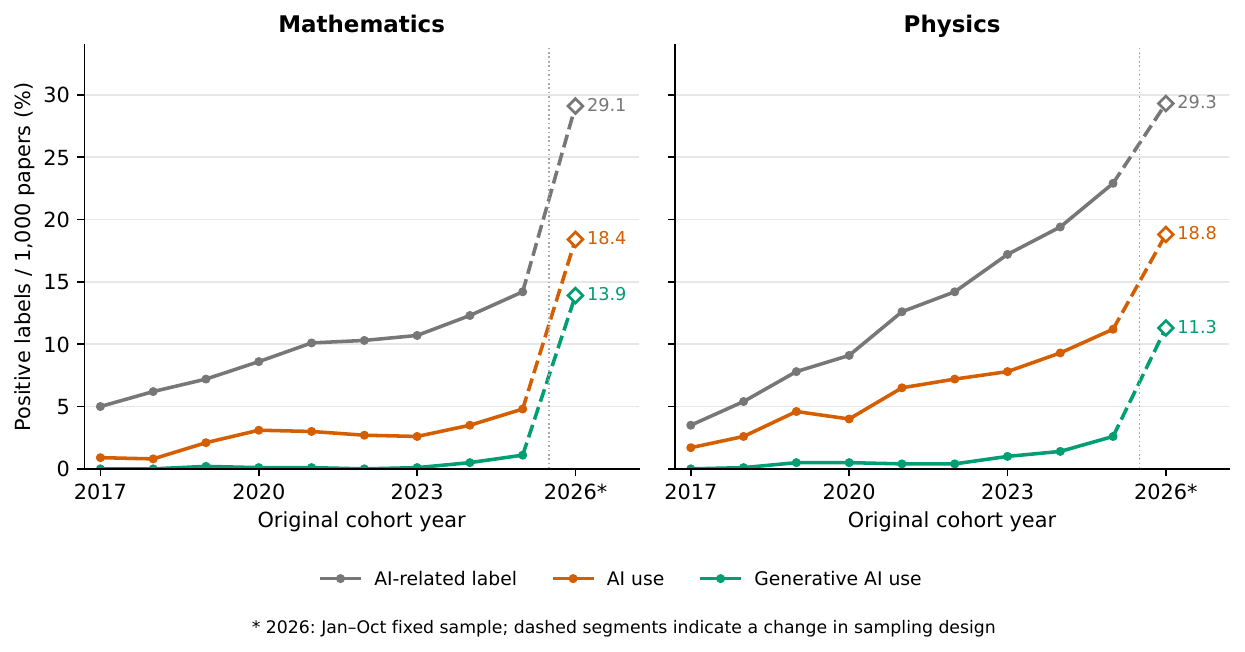}

\caption{Proportions classified positive for AI-related content, broad AI use, and generative AI use in the annual samples. Each year and discipline has n = 1,000, with indeterminate cases retained in the denominator. Solid lines join 2017--2025; dashed segments connect 2025 to the open diamonds for 2026, which represent 100 papers per month for January--October. Dashed segments distinguish the sampling design. Classification uses the retrieved PDF versions, which may include later revisions. Full-year paper-count extrapolations appear separately in Figs. 1 and 2; annual sampling is described in Appendix A2.}

\label{fig:fig03}

\end{figure}

In the 2026 annual samples, broad AI use reached 18.4\% in mathematics and 18.8\% in physics; generative AI use reached 13.9\% and 11.3\%, respectively. Reports of use were substantially more frequent in these recent samples, particularly for generative tools. This annual comparison motivates examining when the changes appeared within the year. Appendix A2 describes the sampling designs.

The disciplinary comparison also changed. Physics had higher broad AI-use proportions in earlier annual cohorts, whereas the two disciplines were close in the recent samples, with mathematics showing higher generative AI use. This relates to the capability--task fit emphasized by Gao and Wang \cite{ref14} and raises a further question: have new tools changed the research activities in which AI is used?

The annual comparison therefore leaves two observations to examine more closely: substantially higher use in recent samples and convergence between mathematics and physics in broad AI use. Did the change accumulate gradually throughout the year, or was it concentrated in particular months? Which research activities accompanied the additional use? Stage 3 turns to monthly samples from 2026 to examine when changes appeared and which activities involved AI.

\subsection{Stage 3 Acceleration and differentiation within the year}

The annual comparison raises a question that requires a finer time scale: how did the recent increase in AI-use reports unfold within the year, and which research activities were involved? We first compare monthly paper counts, then follow full-text reports through task categories and subfields. This locates the increase in particular months and identifies activities worth examining in the enlarged samples.

\subsubsection{Mathematics paper-count growth diverges after midyear}

For the complete identifier months January--September, mathematics increased from 31,027 papers in 2025 to 44,457 in 2026, a rise of 43.3\%; physics increased from 62,806 to 75,306, or 19.9\%. Over the same period, the arXiv total increased by 30.0\% and computer science by 35.6\% (Table I). Mathematics grew faster than these comparisons. Its long-term decline in share, seen in Stage 2, thus coexists with faster recent growth in paper counts, motivating a closer look at the monthly pattern.

\begin{table}[htbp]

\caption{January--September paper counts and year-over-year growth. Disciplinary counts use identifier months and a unique primary classification. No full-year extrapolation is included.}

\label{tab:1}

\centering

\small

\setlength{\tabcolsep}{7pt}

\renewcommand{\arraystretch}{1.22}

\begin{tabular}{lrrr}

\hline\hline

Discipline & Jan.--Sep. 2025 & Jan.--Sep. 2026 & Growth \\

\hline

Mathematics & 31,027 & 44,457 & 43.3\% \\

Physics & 62,806 & 75,306 & 19.9\% \\

Computer science & 95,071 & 128,896 & 35.6\% \\

All disciplines & 208,241 & 270,685 & 30.0\% \\

\hline\hline

\end{tabular}

\end{table}

The difference becomes clearer when the totals are separated by month. Mathematics paper counts were 8.7\% above the corresponding month a year earlier in January, 47.9\% in June, 80.9\% in August, and 111.7\% in September (Fig. 4 and Table II). The increase became markedly larger after midyear, with fluctuations along the way. September mathematics counts rose from 3,949 to 8,360, exceeding twice the count a year earlier. Physics increased from 8,095 to 10,551 in the same month, or 30.3\%.

\setcounter{figure}{3}

\begin{figure}[htbp]

\centering

\includegraphics[width=\linewidth,height=.66\textheight,keepaspectratio]{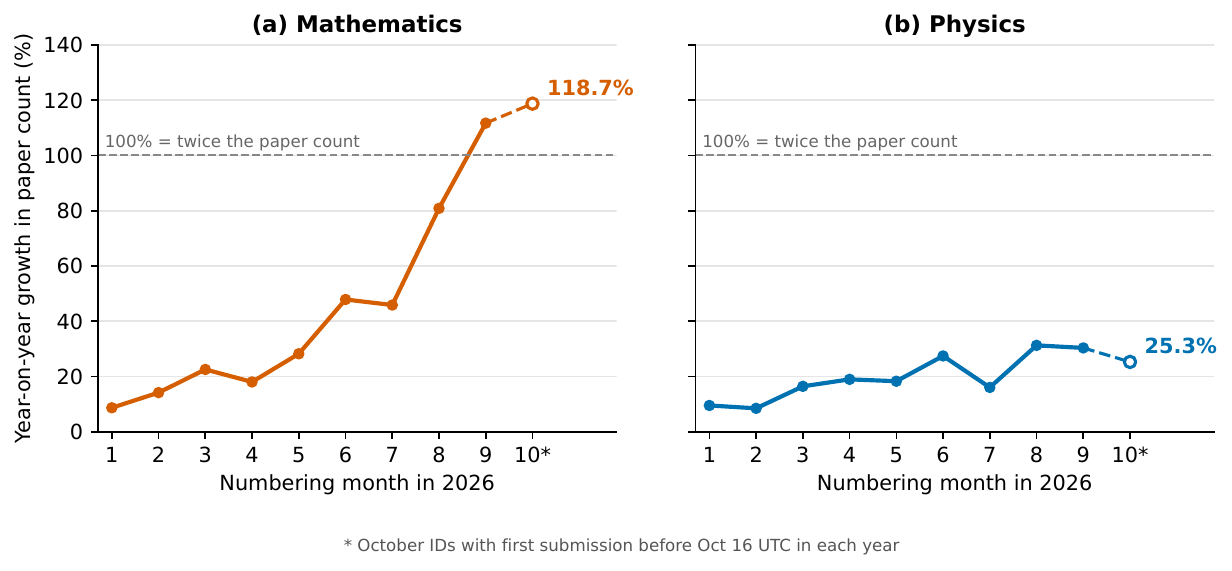}

\caption{Year-over-year increases in mathematics and physics paper counts by identifier month, relative to the corresponding selection in 2025. Both panels use a 0--140\% vertical scale; the dashed 100\% line marks twice the previous count. January--September are complete identifier months. October open symbols include October identifiers first submitted before October 16 UTC in the respective year, including earlier submissions, and are connected to September by dashed lines. Monthly values appear in Table II.}

\label{fig:fig04}

\end{figure}

\begin{table}[htbp]

\caption{Increases in 2026 paper counts over the corresponding 2025 selections, by identifier month. October* includes October identifiers first submitted before October 16 UTC in the respective year, including earlier submissions; January--September are complete months. Increase = (2026 count / 2025 count \(-\) 1) \(\times\) 100\%.}

\label{tab:2}

\centering

\small

\setlength{\tabcolsep}{7pt}

\renewcommand{\arraystretch}{1.22}

\begin{tabular}{lrr}

\hline\hline

Identifier month & Mathematics count growth & Physics count growth \\

\hline

1 & 8.7\% & 9.5\% \\

2 & 14.2\% & 8.5\% \\

3 & 22.5\% & 16.4\% \\

4 & 18.0\% & 19.0\% \\

5 & 28.2\% & 18.3\% \\

6 & 47.9\% & 27.4\% \\

7 & 45.9\% & 16.0\% \\

8 & 80.9\% & 31.3\% \\

9 & 111.7\% & 30.3\% \\

10* & 118.7\% & 25.3\% \\

\hline\hline

\end{tabular}

\end{table}

The October comparison extends this observation to the latest cutoff. For both years, we select October identifiers and retain records first submitted before October 16 UTC in the respective year, including records first submitted before October. Under this common rule, mathematics increased from 2,091 to 4,574 papers, or 118.7\%; physics increased from 4,151 to 5,200, or 25.3\%. October is incomplete, but the mathematics count again exceeds twice that for the corresponding selection a year earlier. Open symbols and dashed lines distinguish October in the figure.

Tracking output through August 2026, Nee, Zhong, and Ni reported that mathematics archive-list entries for January--August had increased by 33.5\% over the corresponding period a year earlier. They used historical trajectories in other categories to construct a comparison baseline and identify anomalous growth in mathematics \cite{ref16}. Their archive lists include cross-listed papers, whereas we count unique identifiers by primary classification; the growth rates must therefore be interpreted within their respective counting conventions. We extend the observation to September and the October cutoff, finding a further widening of year-over-year growth in mathematics paper counts. Following their proposal to connect manuscript-level evidence, we next examine full texts to identify reported AI uses and their variation across months and subfields.

\subsubsection{Generative AI use in mathematics overtakes physics in June}

To examine AI-use reports alongside the increase in paper counts, we read the monthly full-text samples. Within each identifier month and discipline, we process identifiers in ascending order and include the first 1,000 papers for which full text is successfully retrieved, classifying the versions actually obtained. Discipline-level and subfield tables use the same samples; all denominators include indeterminate cases. We first compare January--September and mark the partial October snapshot separately. Appendix A3 gives the complete sampling rules.

Early in the year, reports of generative AI use were more common in physics: 45/1,000 (4.5\%) in January, compared with 17/1,000 (1.7\%) in mathematics. In June, mathematics reached 6.6\%, slightly exceeding physics at 5.3\%. Mathematics then rose to 12.2\% in July, 21.8\% in August, and 30.4\% in September, compared with 13.4\% in physics in September (Fig. 5). After the relative positions reversed in June, the gap widened over subsequent months.

From January to September, generative AI use increased by 28.7 percentage points in mathematics and 8.9 percentage points in physics. Broad AI use followed a similar pattern, rising from 5.2\% to 33.6\% in mathematics and from 12.7\% to 21.3\% in physics. The high recent proportions in the annual comparison thus correspond to a faster increase during the second half of the year in the mathematics monthly samples.

\setcounter{figure}{4}

\begin{figure}[htbp]

\centering

\includegraphics[width=\linewidth,height=.66\textheight,keepaspectratio]{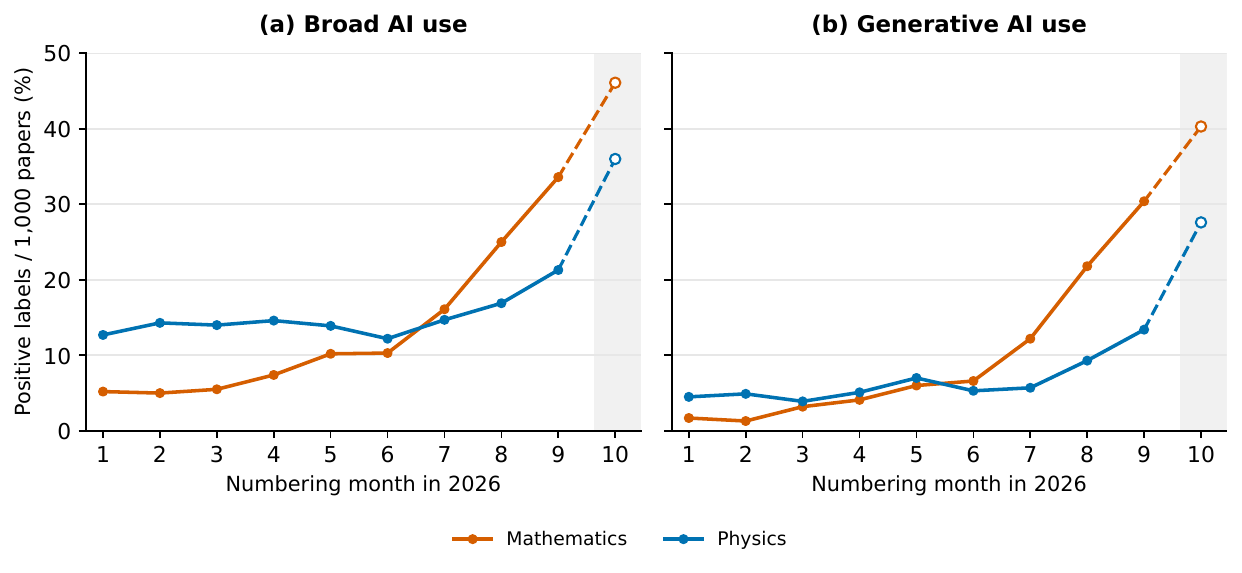}

\caption{Monthly AI use in 2026. (a) Broad AI use. (b) Generative AI use. Each discipline has n = 1,000 per month, including indeterminate cases in the denominator; both panels use a 0--50\% vertical scale. October is a partial-month snapshot, distinguished by open symbols and dashed segments. Within each discipline and identifier month, the sample comprises the first 1,000 successfully retrieved full texts in ascending identifier order.}

\label{fig:fig05}

\end{figure}

In the October snapshot, generative AI use was 403/1,000 (40.3\%) in mathematics and 276/1,000 (27.6\%) in physics; broad AI use was 46.1\% and 36.0\%, respectively. Physics also showed a larger increase in this snapshot. The next question is therefore more specific: which activities do these additional reports involve? Did use increase in the same activities in both disciplines, or did the activities follow different trajectories?

\subsubsection{Exploration rises in August and checking approaches it in October}

We first distinguish writing assistance, mathematical exploration or argument development, content checking, and numerical uses. Mathematical exploration or argument development records explicit reports of AI assistance with mathematical ideas, exploration, or arguments; Section II describes the definition and classification boundaries. These indicators cover conventional and generative AI, are assessed separately, and can overlap within a paper.

The July--August change in mathematics is particularly informative. Exploration or argument development increased from 67/1,000 (6.7\%) to 148/1,000 (14.8\%), a rise of 8.1 percentage points. Writing assistance increased from 9.3\% to 14.5\%, or 5.2 percentage points. By August, exploration and writing assistance were recorded at similar levels. The increase within the year therefore included activities involving ideas and arguments.

\setcounter{figure}{5}

\begin{figure}[htbp]

\centering

\includegraphics[width=\linewidth,height=.66\textheight,keepaspectratio]{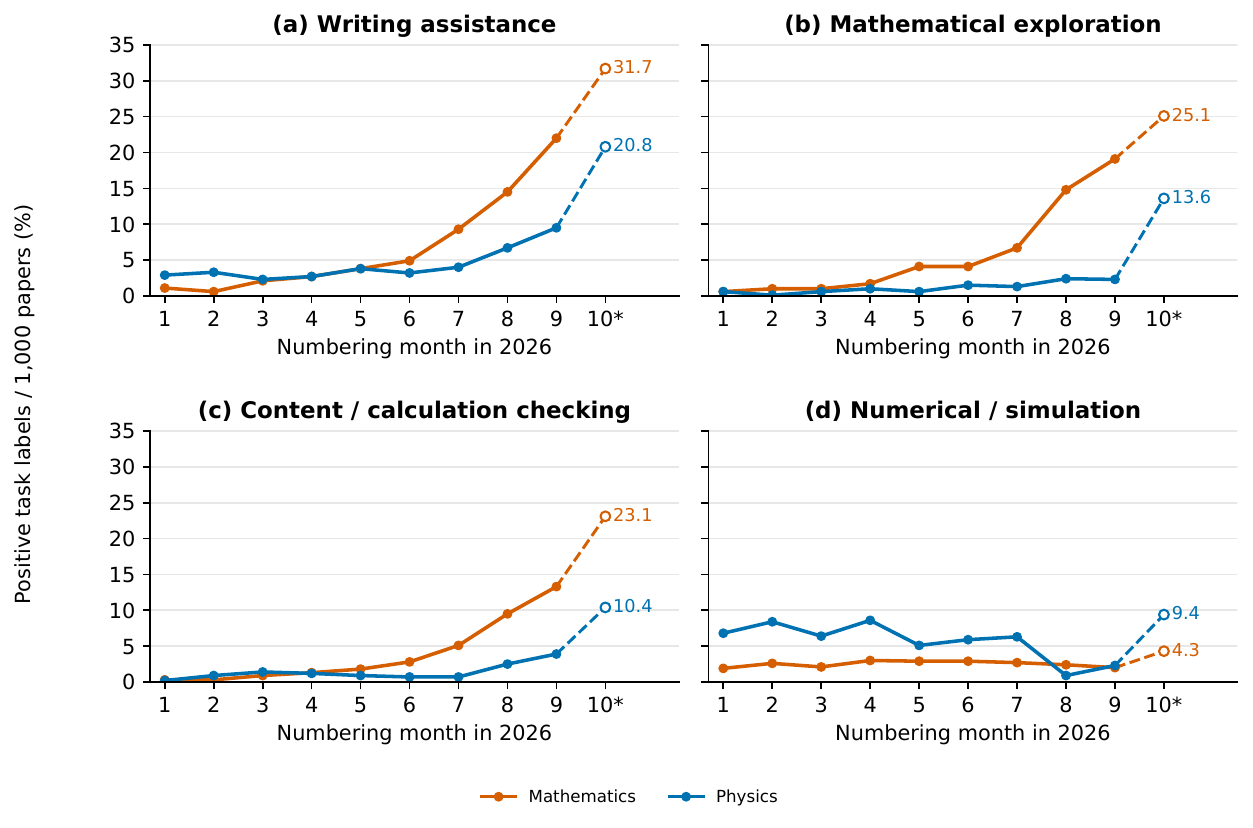}

\caption{Monthly research uses during January--October. (a) Writing assistance. (b) Exploration or argument development. (c) Content checking. (d) Numerical solving, approximation, or simulation. All panels compare mathematics and physics on a 0--35\% vertical scale. Each discipline has n = 1,000 per month. Uses can overlap and cover broad AI. Open symbols and dashed segments mark the partial October snapshot.}

\label{fig:fig06}

\end{figure}

Content checking followed a different trajectory. In mathematics it accounted for 9.5\% in August and 13.3\% in September, compared with exploration proportions of 14.8\% and 19.1\%. In the October snapshot, checking reached 231/1,000 (23.1\%), approaching exploration at 251/1,000 (25.1\%). Both activities had become visible at substantial levels in these papers, although their monthly increases differed. Because the indicators were classified separately, these comparisons concern their respective counts and proportions; examining how individual papers combine exploration and checking requires further full-text study.

Numerical solving, approximation, or simulation showed another pattern. In mathematics, monthly counts ranged from 19--30/1,000 (1.9--3.0\%) during January--September and reached 43/1,000 (4.3\%) in the October snapshot. The corresponding physics values were 9--86/1,000 (0.9--8.6\%) and 94/1,000 (9.4\%) [Fig. 6(d)]. Numerical uses were more common in physics in most months and fluctuated within the year. These task-specific patterns raise a further question: was the increase in exploration concentrated in particular subfields, and where were numerical uses most prominent?

\subsubsection{Combinatorics gives a concrete view of the August increase}

Subfield-level tool reports offer an initial clue. In combinatorics (math.CO), generative AI use rose from 3/107 (2.8\%) in January to 58/124 (46.8\%) in September. In analysis of partial differential equations (math.AP), the September proportion was 24/103 (23.3\%). Both showed later increases, but their proportions differed substantially [Figs. 7(a) and 7(b)].

\setcounter{figure}{6}

\begin{figure}[htbp]

\centering

\includegraphics[width=\linewidth,height=.66\textheight,keepaspectratio]{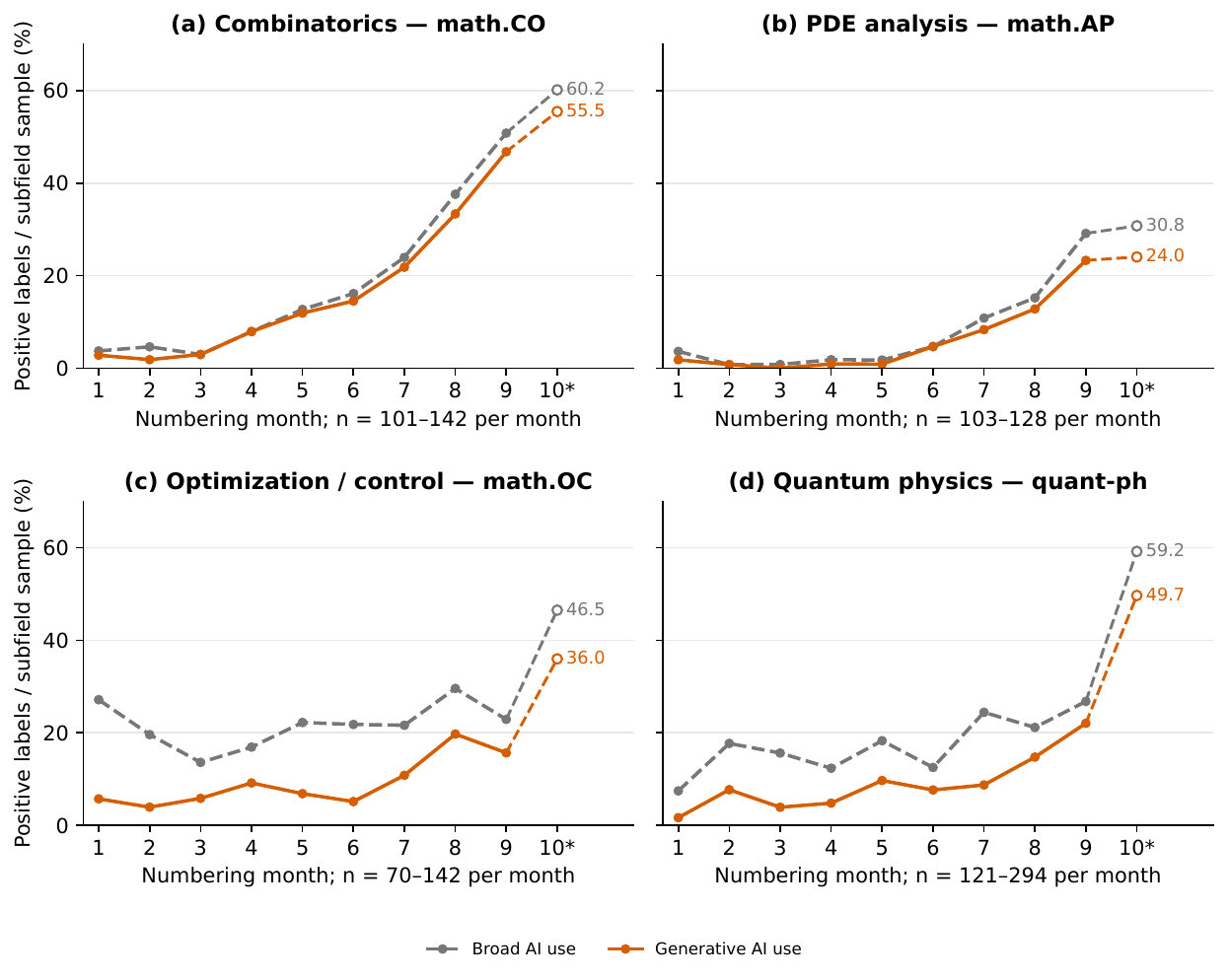}

\caption{(a--d) Monthly tool-use proportions in four subfields, using the same monthly samples as the discipline-level tables. Gray dashed lines indicate broad AI use; orange lines indicate generative AI use. All panels use a 0--70\% vertical scale. Open symbols and dashed segments distinguish the partial October snapshot. Examples were selected using pooled January--September sample sizes and contrasting trajectories. Each denominator includes all papers in that month and subfield, including indeterminate cases. Monthly sample-size ranges are shown in the panels.}

\label{fig:fig07_a-d}

\end{figure}

Optimization and control (math.OC) followed a different path. Broad AI use was already 27.1\% in January and was 22.9\% in September, whereas generative AI use rose from 5.7\% to 15.7\%. Separating the two indicators reveals different directions of change within this subfield [Fig. 7(c)] and distinguishes its trajectory from combinatorics.

For exploration specifically, combinatorics recorded 18/142 papers (12.7\%) in July and 41/141 (29.1\%) in August. The subfield sample sizes were almost identical, while the exploration proportion increased by 16.4 percentage points. This provides a concrete example of the August change in mathematics overall. Over the same interval, exploration in analysis of partial differential equations rose more gradually, from 6/120 (5.0\%) to 10/125 (8.0\%) [Fig. 7(e)]. These comparisons show differing degrees of change across mathematical subfields.

In the October snapshot, exploration reached 53/128 (41.4\%) in combinatorics, 17/104 (16.3\%) in analysis of partial differential equations, and 24/114 (21.1\%) in optimization and control. The same use category had different proportions across subfields, bringing the analysis closer to the task emphases examined in the next stage.

\subsubsection{The October physics snapshot points toward quantum research}

Physics recorded 1--24/1,000 exploration cases per month during January--September, reaching 136/1,000 (13.6\%) in the October snapshot. Writing assistance increased from 95/1,000 in September to 208/1,000 in October, and content checking from 39/1,000 to 104/1,000 (Fig. 6). Changes in the recent physics snapshot thus also involved exploration and checking.

Quantum physics (quant-ph) provides a particularly important clue. Its generative AI-use proportion rose from 28/127 (22.0\%) in September to 146/294 (49.7\%) in October; exploration or argument development rose from 12/127 (9.4\%) to 106/294 (36.1\%) [Figs. 7(d) and 7(f)]. Across the physics monthly samples, positive exploration cases increased by a net 113 papers between September and October, of which quantum physics accounted for a net 94. This decomposition of counts between two samples points toward a subfield worth closer reading.

\setcounter{figure}{6}

\begin{figure}[htbp]

\centering

\includegraphics[width=\linewidth,height=.66\textheight,keepaspectratio]{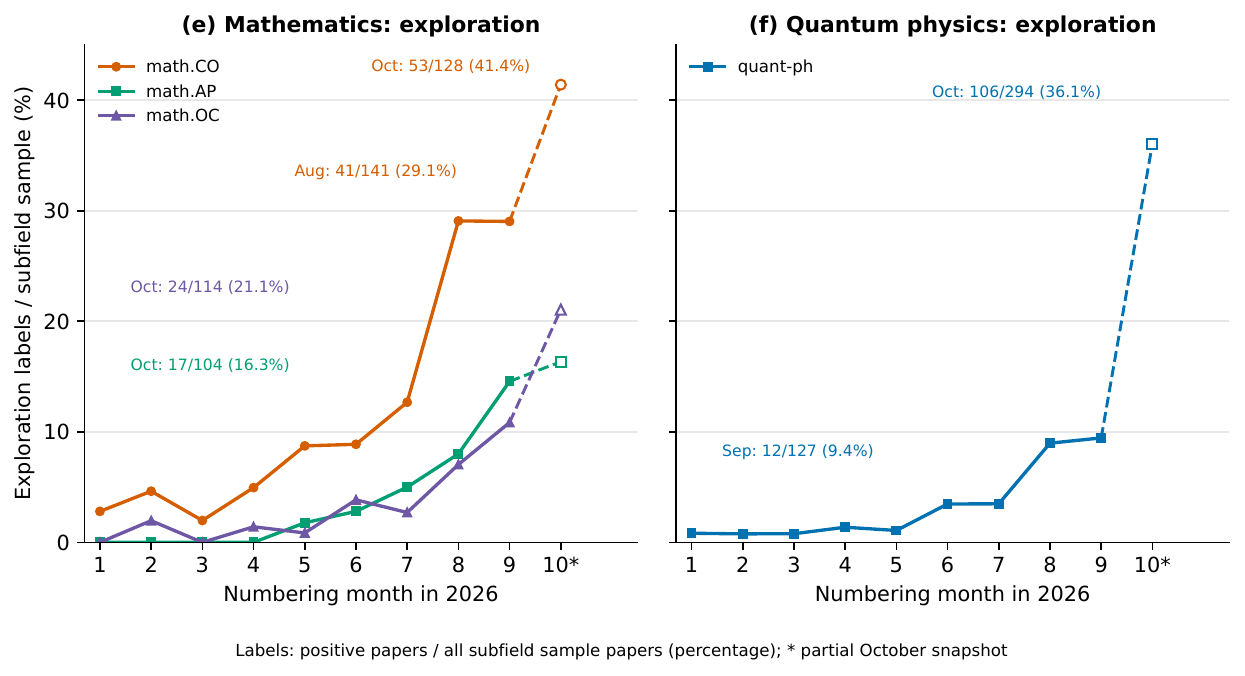}

\caption{(e--f) Changes in exploration or argument development within the same monthly samples. (e) Combinatorics, analysis of partial differential equations, and optimization and control. (f) Quantum physics. Each point divides positive counts by all papers in the corresponding month and subfield, including indeterminate cases; both panels use a 0--45\% vertical scale. Labels give the numerator, denominator, and proportion for comparisons discussed in the text. Open symbols and dashed segments distinguish the partial October snapshot.}

\label{fig:fig07_e-f}

\end{figure}

This example also shows why discipline-level averages should be read alongside subfield proportions and sample sizes. Quantum physics increased from 127/1,000 (12.7\%) of the physics monthly sample in September to 294/1,000 (29.4\%) in October, while its internal exploration proportion also increased. Both observations hold, so changes in the average must be interpreted together with sample composition. October remains a partial-month sample drawn from the beginning of the identifier sequence; the clue warrants examination in a larger sample.

\subsubsection{From changes within the year to subfield research emphases}

The monthly comparison shows that increases in exploration and checking followed different trajectories across months and subfields. Combinatorics and quantum physics are particularly informative. How are their exploration uses distributed in larger samples, and what different emphases emerge for other activities?

Stage 4 therefore uses the enlarged October samples of 4,448 mathematics papers and 5,151 physics papers to compare exploration, checking, and numerical uses across subfields, seeking the activities in which new paths for exploration may be emerging.

\subsection{Stage 4 Exploration uses and differing paths across subfields}

\subsubsection{Where tools have entered mathematical research}

In the enlarged October samples, mathematics had proportions of 55.2\% for AI-related content, 47.6\% for actual AI use, and 40.0\% for generative AI use. The corresponding physics proportions were 40.7\%, 31.5\%, and 22.6\% (Fig. 8 and Table III). The physics sample comprised 5,151 papers across 51 subfields; mathematics comprised 4,448 across 30 subfields. Both samples are defined by October identifiers and compare tools and uses in successfully retrieved and classified full texts; Appendix A3 describes their sources. Generative tools were reported in substantial proportions of both samples, with the higher proportion in mathematics.

\setcounter{figure}{7}

\begin{figure}[htbp]

\centering

\includegraphics[width=\linewidth,height=.66\textheight,keepaspectratio]{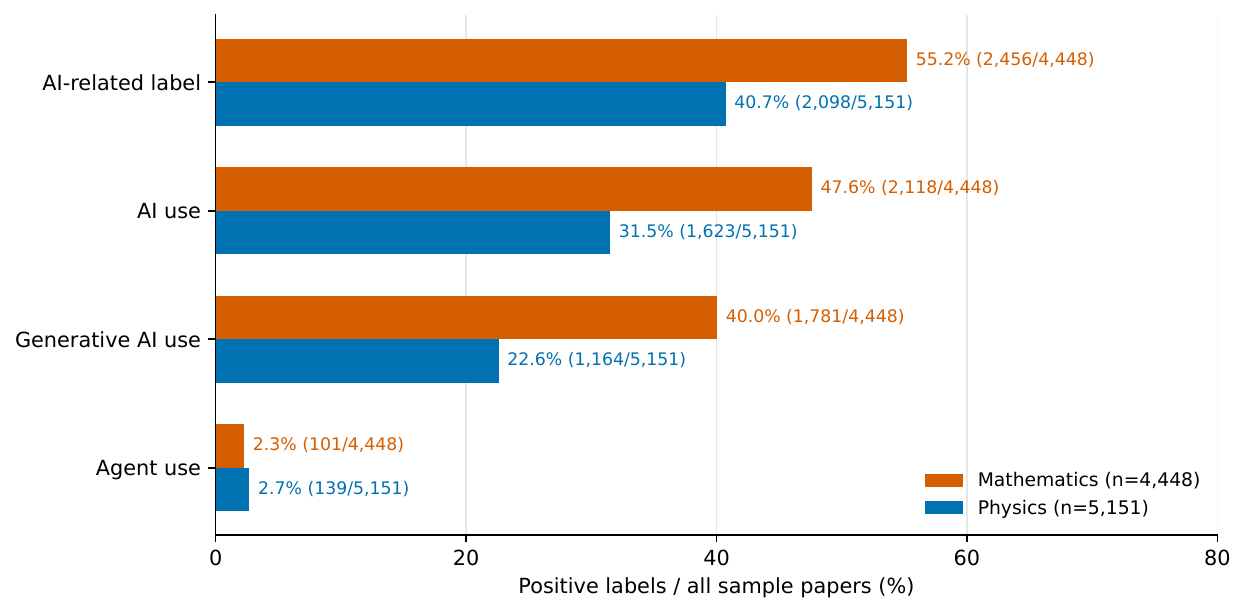}

\caption{Reported tool use in the enlarged October samples. Bars show positive counts as proportions of all sample papers; labels give positive counts divided by the full sample size. Mathematics has n = 4,448 and physics n = 5,151. Indicators are classified independently, and all papers remain in each denominator. Appendix A3 describes the sampling scope; Table III lists indeterminate counts.}

\label{fig:fig08}

\end{figure}

\begin{table}[htbp]

\caption{Tool-use counts and indeterminate classifications in the enlarged October samples. Mathematics: n = 4,448; physics: n = 5,151. Both samples contain successfully retrieved and classified full texts; see Appendix A3.}

\label{tab:3}

\centering

\small

\setlength{\tabcolsep}{7pt}

\renewcommand{\arraystretch}{1.22}

\begin{tabular}{lrrrr}

\hline\hline

Indicator & \shortstack[r]{Mathematics\\positive / all} & \shortstack[r]{Mathematics\\indeterminate} & \shortstack[r]{Physics\\positive / all} & \shortstack[r]{Physics\\indeterminate} \\

\hline

AI-related & \shortstack[r]{2,456/4,448\\(55.2\%)} & 0 & \shortstack[r]{2,098/5,151\\(40.7\%)} & 1 \\

Actual AI use & \shortstack[r]{2,118/4,448\\(47.6\%)} & 2 & \shortstack[r]{1,623/5,151\\(31.5\%)} & 7 \\

Generative AI use & \shortstack[r]{1,781/4,448\\(40.0\%)} & 259 & \shortstack[r]{1,164/5,151\\(22.6\%)} & 89 \\

Agent use & \shortstack[r]{101/4,448\\(2.3\%)} & 2 & \shortstack[r]{139/5,151\\(2.7\%)} & 0 \\

\hline\hline

\end{tabular}

\end{table}

These reports also extend beyond mathematical work on AI itself. In mathematics, 1,781 papers were positive for generative AI use, while 155 were positive for ``research on AI itself,'' with no indeterminate cases for the latter indicator. Even if the overlap were maximal, at least 1,626 papers, or 36.6\% of the full sample, would be positive for generative AI use without being labeled as research on AI itself. This set-theoretic lower bound, derived from two marginal counts, gives a minimum estimate of generative-tool use in other mathematical activities.

Agent use was reported in 101 mathematics papers (2.3\%) and 139 physics papers (2.7\%). These samples document many AI uses, with fewer papers explicitly reporting agent tools. The latter offer cases for examining how researchers organize agent-based work.

\subsubsection{Mathematical exploration and checking are already visible at scale}

Mathematics recorded 1,187 papers (26.7\%) for exploration or argument development and 942 (21.2\%) for content checking. The corresponding physics counts were 407 (7.9\%) and 443 (8.6\%) (Fig. 9). These reports bear directly on the question of new paths for exploration: substantial numbers of mathematics papers explicitly described AI assistance with exploration, arguments, or checking. Writing assistance was also common, at 1,435 papers (32.3\%) in mathematics and 872 (16.9\%) in physics.

Figure 9 places ``substantive research tasks'' in a separate, lightly shaded block. This composite indicator identifies papers that specifically report AI performing substantive research tasks, such as training or running machine-learning models for prediction, classification, reconstruction, or numerical-solution experiments. It is classified independently under its own definition and can overlap with research on AI itself and the individual uses shown above it. Its proportion must therefore be interpreted under that definition and cannot be obtained by adding the other proportions. The indicator was positive in 1,140 mathematics papers (25.6\%) and 1,267 physics papers (24.6\%). These similar composite proportions coexist with different emphases among specific uses. The composite indicator and individual-use indicators are assessed separately.

\setcounter{figure}{8}

\begin{figure}[htbp]

\centering

\includegraphics[width=\linewidth,height=.66\textheight,keepaspectratio]{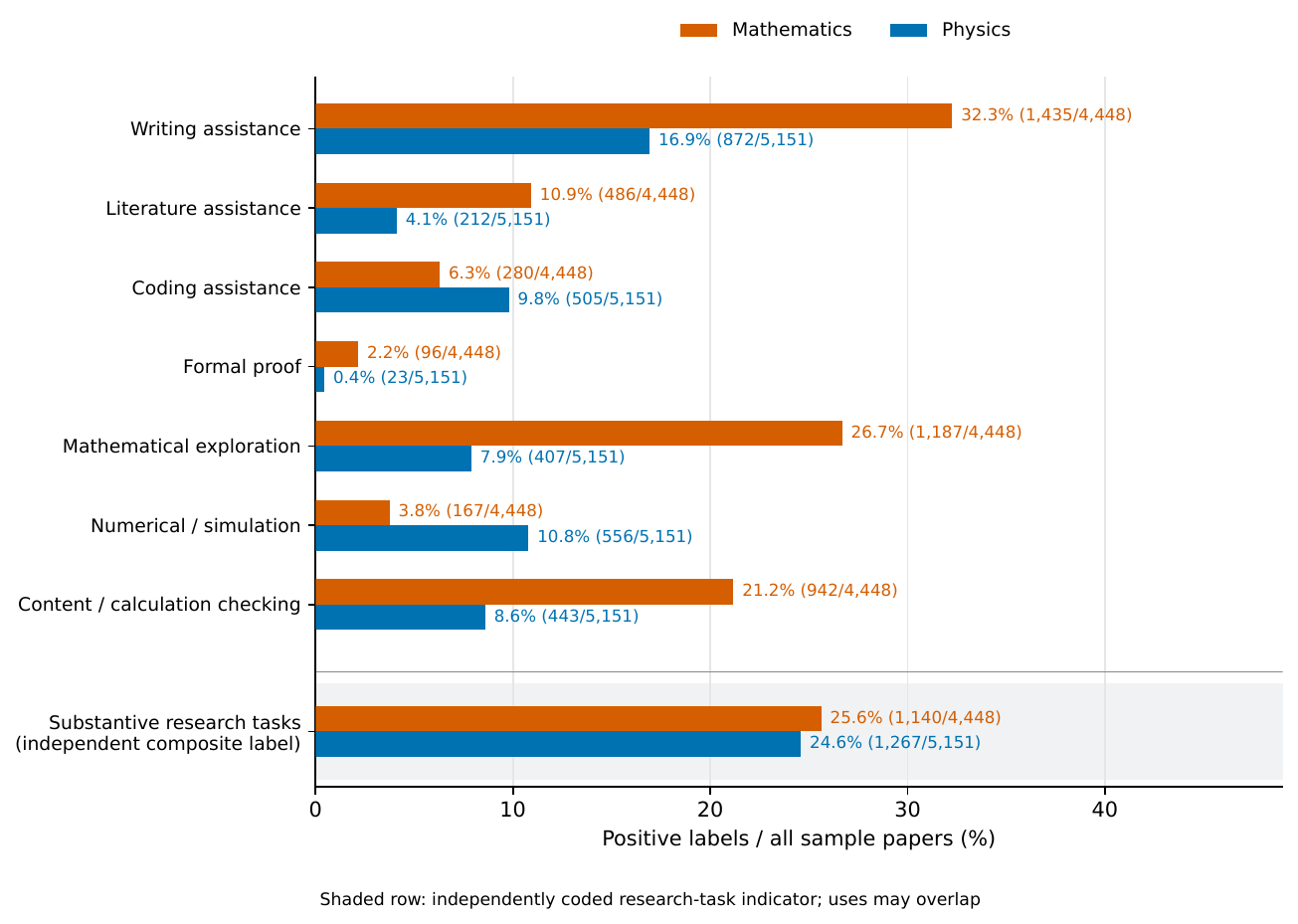}

\caption{Research uses of AI in the enlarged October samples. Individual uses appear above; the lightly shaded lower block shows the independently classified composite indicator for substantive research tasks. Examples include training or running machine-learning models for prediction, classification, reconstruction, or numerical-solution experiments. This indicator can overlap with research on AI itself and the uses above it; proportions are calculated separately. Labels show positive proportions and positive counts divided by all sample papers, with n = 4,448 for mathematics and n = 5,151 for physics. Individual uses and the composite indicator are assessed separately.}

\label{fig:fig09}

\end{figure}

Physics was more prominent in two other activities: coding assistance, at 505 papers (9.8\%), and numerical solving, approximation, or simulation, at 556 (10.8\%). Mathematics recorded 280 (6.3\%) and 167 (3.8\%), respectively. These comparisons suggest that new forms of participation may develop according to research needs. Work that involves trying arguments provides cases for studying AI assistance with exploration and checking; computational and simulation work provides cases for studying coding and numerical tools.

Formal proof offers a more specific comparison. Actual Lean use was reported in 130 mathematics papers (2.9\%), AI-assisted Lean use in 92, and AI-assisted formal proof in 96. The corresponding physics counts were 31, 23, and 23. Exploration and checking occurred in more papers, whereas formal proof was concentrated in more specific activities. Each indicator follows its own definition and retains indeterminate cases. Close reading can clarify how these activities work together.

These observations relate to Kusumegi et al.'s question of whether newer tools may alter the mechanisms of participation \cite{ref15}. Recent papers record multiple uses beyond writing. We next compare subfields to identify where those uses are most prominent.

\subsubsection{Quantum physics resembles mathematics while materials research differs}

When exploration, checking, coding, and numerical work are considered separately, which subfields have the highest proportions? Figures 10 and 11 give each use its own panel and display the top three subfields in mathematics and physics, respectively. Rankings use positive counts divided by all papers in the subfield sample. Numerators and denominators are shown so that the sample sizes underlying high proportions remain visible. To limit the effect of very small samples on rankings, only subfields with at least 50 papers are included, ordered by decreasing use proportion; open symbols mark samples of 50--99 papers.

\setcounter{figure}{9}

\begin{figure}[htbp]

\centering

\includegraphics[width=\linewidth,height=.66\textheight,keepaspectratio]{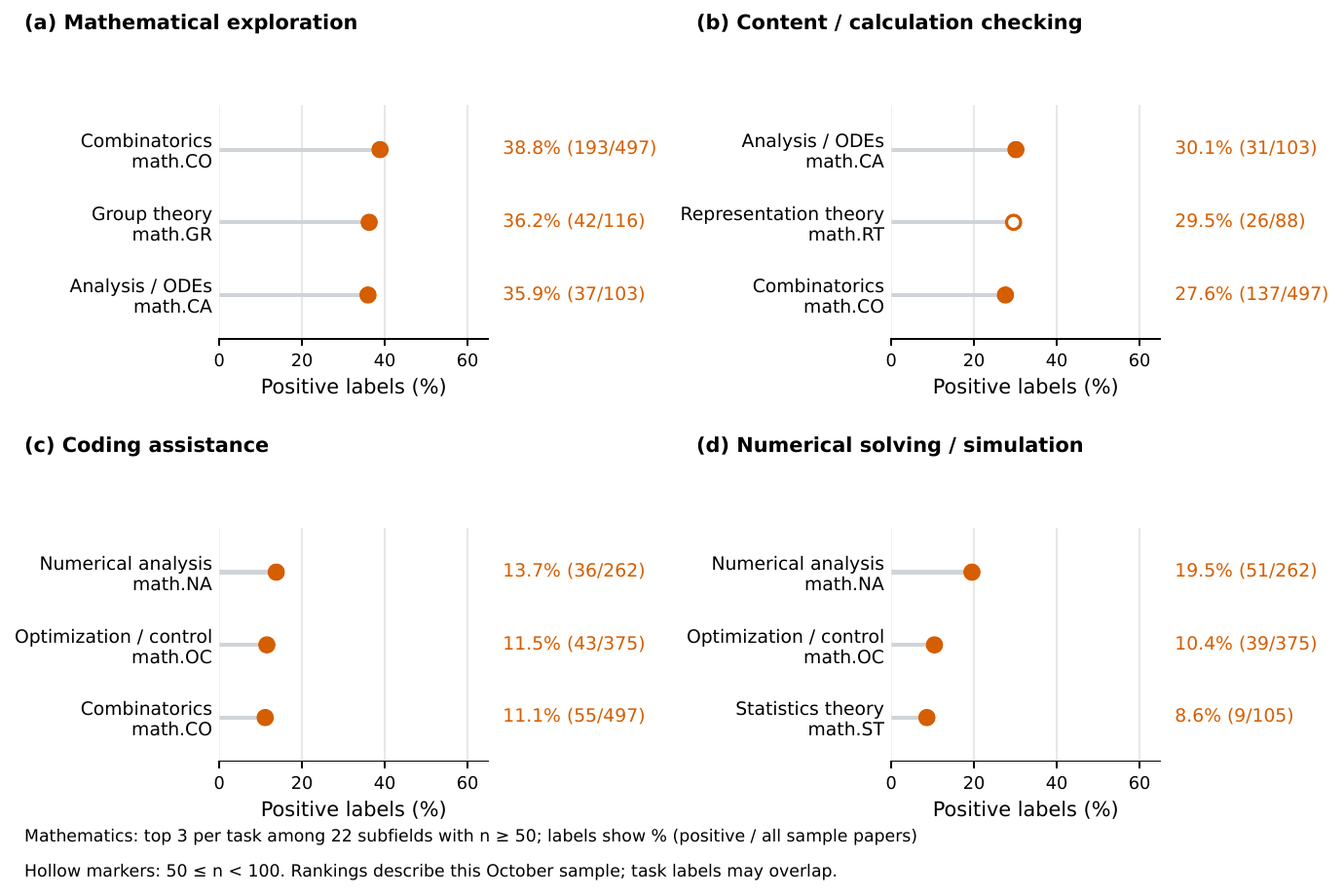}

\caption{The three mathematics subfields with the highest proportions for each of four research uses in the enlarged October sample. (a) Exploration or argument development. (b) Content checking. (c) Coding assistance. (d) Numerical solving, approximation, or simulation. Each panel ranks subfields with n \(\geq\) 50 by positive counts divided by all papers, showing proportions and numerators/denominators. Open symbols mark 50 \(\leq\) n < 100. All panels and Fig. 11 share a 0--65\% horizontal scale; denominators include indeterminate cases. Rankings describe use proportions in these enlarged October 2026 samples. Proportions in smaller subfield samples (50--99 papers) are more sensitive to changes of a few papers and should be read alongside sample sizes.}

\label{fig:fig10}

\end{figure}

Combinatorics ranked first for exploration among the subfields displayed in Fig. 10: 193 of 497 papers (38.8\%) explicitly reported exploration or argument development, and 137 (27.6\%) reported content checking. In analysis of partial differential equations (math.AP), which had a comparable sample size of 520 papers, the proportions were 16.7\% and 14.6\%, respectively. Tool use also differed: broad and generative AI use were 58.4\% and 51.9\% in combinatorics, compared with 34.6\% and 27.5\% in analysis of partial differential equations. Distinct degrees of tool participation and task emphases are thus visible within mathematics.

The corresponding comparison in physics reveals another notable pattern. Of 1,052 quantum physics papers, 414 (39.4\%) reported generative AI use and 265 (25.2\%) reported exploration or argument development. Each marginal proportion was close to its mathematics-wide counterpart, 40.0\% and 26.7\%. Quantum physics also ranked first for exploration among the physics subfields displayed in Fig. 11. For numerical uses, the top three were atmospheric and oceanic physics, computational physics, and chemical physics. Different tasks therefore bring different subfields to the fore.

\setcounter{figure}{10}

\begin{figure}[htbp]

\centering

\includegraphics[width=\linewidth,height=.66\textheight,keepaspectratio]{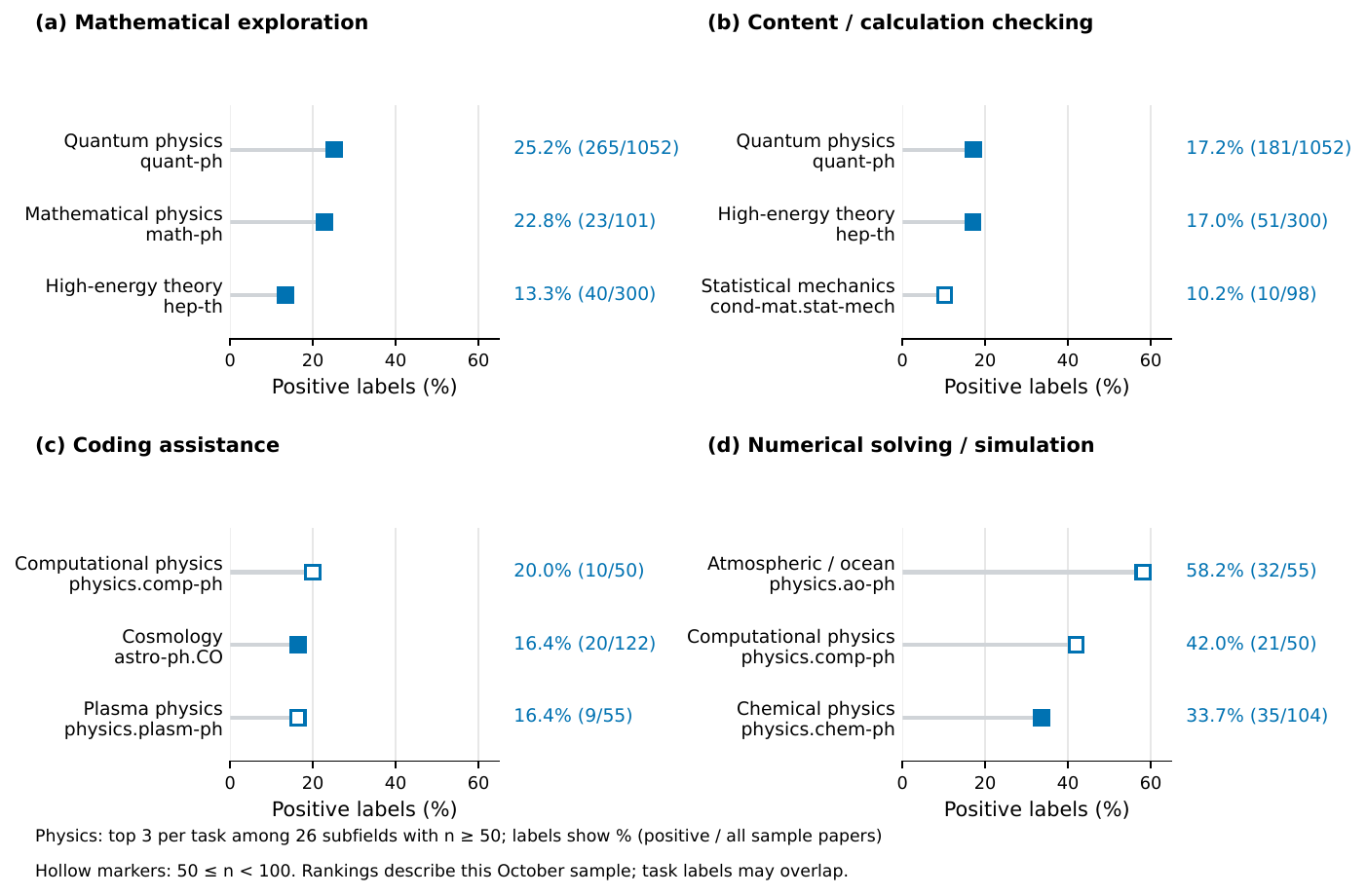}

\caption{The three physics subfields with the highest proportions for each of four research uses in the enlarged October sample. Uses, ranking rules, and the 0--65\% horizontal scale match Fig. 10. Each use is ranked among subfields with n \(\geq\) 50. Labels give positive proportions and positive counts divided by all papers; open symbols mark 50 \(\leq\) n < 100. Uses can overlap. Rankings describe use proportions in these enlarged October 2026 samples. Proportions in smaller subfield samples (50--99 papers) are more sensitive to changes of a few papers and should be read alongside sample sizes.}

\label{fig:fig11}

\end{figure}

The 315 materials science papers (cond-mat.mtrl-sci) showed a different distribution: 15.6\% reported generative AI use, 1.9\% exploration or argument development, and 28.6\% numerical solving and simulation. The numerical-use proportion in quantum physics was 7.6\%. Broad AI use was 38.1\% in materials science and 48.2\% in quantum physics. This contrast remains clear in the enlarged samples: quantum research approaches mathematics in exploration use, while materials research emphasizes numerical work.

In Fig. 11, numerical uses accounted for 32/55 papers (58.2\%) in atmospheric and oceanic physics, 21/50 (42.0\%) in computational physics, and 35/104 (33.7\%) in chemical physics, all above the physics-wide proportion of 10.8\%. Together, however, these three subfields comprised only 209 papers, or 4.1\% of the physics sample. The overall proportion also depends on the sizes and use distributions of other subfields. A relatively low disciplinary average can therefore coexist with strong concentration in particular areas.

This cross-disciplinary comparison suggests a possibility worth testing: research tasks and problem characteristics may explain differences in AI use better than disciplinary labels alone. The similar exploration proportions in quantum research and mathematics motivate comparisons of researcher--AI collaboration, while the numerical emphasis in materials research offers a different case of tool--task fit. Figures 10 and 11 show marginal distributions for each indicator. We next use the additional classifications of quantum physics papers to examine research approaches and topics, then combine tool records with specific cases to trace the research activities underlying these proportions.

\subsubsection{Where exploration is concentrated within quantum physics}

Quantum physics has an exploration proportion close to that of mathematics, but which types of research account for this similarity? We assign additional topic and research-approach labels to the 1,052 papers with quant-ph as their primary classification in the enlarged October sample, based on their research content, and link these labels to the existing paper-level classifications of AI use. The original tool and use records are retained, allowing the comparison across disciplines to be extended to research activities within a single subfield. Appendix A5 summarizes the classification procedure.

According to the Codex AI Agent's assessment of each paper's core contribution, 814 papers were primarily theoretical, 104 were primarily numerical or computational, and 61 each were primarily experimental or combined theory and experiment with comparable emphasis. Each paper is assigned a single primary research approach. Primarily theoretical studies may also employ numerical simulation; the classification therefore distinguishes the main research emphasis of each paper.

Reports of exploration are strongly concentrated. Of the 265 quantum physics papers classified as using AI for mathematical exploration or argument development, 262 were primarily theoretical, accounting for 98.9\% of the positive exploration cases. Primarily theoretical papers constituted 77.4\% of the quantum physics sample, with an internal exploration proportion of 262/814 (32.2\%). The similarity between quantum physics and mathematics thus takes a more specific form: in this sample, AI use involving mathematical ideas and arguments occurred predominantly in quantum research centered on theory.

\setcounter{figure}{11}

\begin{figure}[htbp]

\centering

\includegraphics[width=\linewidth,height=.66\textheight,keepaspectratio]{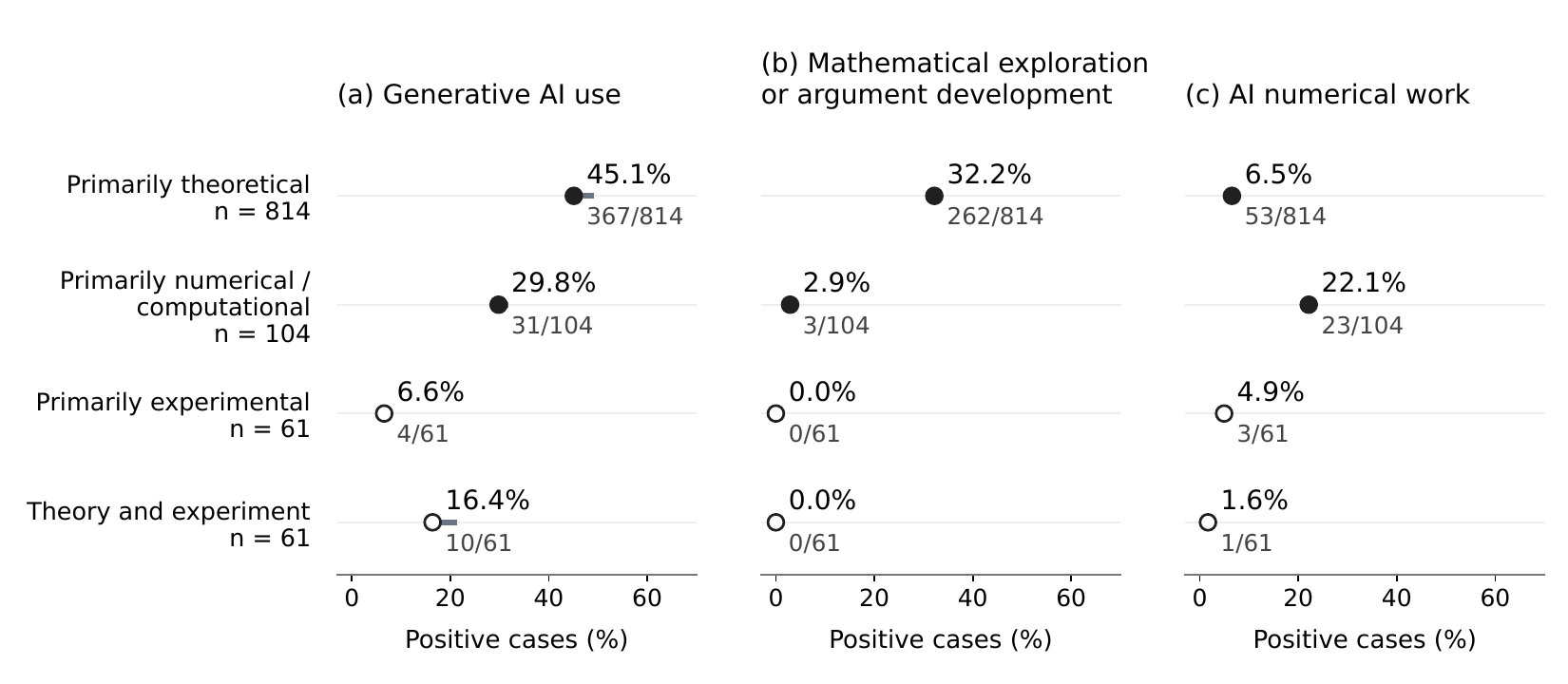}

\caption{AI use and research activities by primary research approach within quantum physics. Panels show generative AI use, mathematical exploration or argument development, and AI-assisted numerical solving, approximation, or simulation. Labels give positive proportions and positive counts divided by all papers in each group; indeterminate cases remain in the denominator. Short gray segments extend from the positive proportion to the upper bound obtained if all indeterminate cases were positive; they are not sampling confidence intervals. Open symbols indicate groups with 50--99 papers. The 12 review or perspective papers are omitted. Primary research approaches are mutually exclusive; uses can overlap. Zero denotes no positive cases in this sample.}

\label{fig:fig12}

\end{figure}

Numerical research reveals another pattern of AI use. Among the 104 primarily numerical or computational papers, actual use of broad AI was recorded in 66/104 (63.5\%), compared with 412/814 (50.6\%) in the theoretical group, but their task distributions differed. Generative AI use and exploration accounted for 45.1\% and 32.2\%, respectively, in the theoretical group, compared with 29.8\% and 2.9\% in the numerical group. AI-assisted numerical solving, approximation, or simulation was more prominent in the numerical group, at 23/104 (22.1\%), compared with 53/814 (6.5\%) in the theoretical group (Fig. 12). Even within a single subfield, greater AI use can accompany different patterns of research activity.

Generative AI use accounted for 4/61 (6.6\%) of the primarily experimental group and 10/61 (16.4\%) of the group combining theory and experiment, both below the theoretical group in this sample. Neither group had positive cases of mathematical exploration or argument development. This suggests a direction for future inquiry: when research centers on experiments, which activities involve AI, and how might it help researchers select and adapt experimental procedures in response to measurement evidence?

\subsubsection{From named tools to specific research activities}

Research topics provide another perspective. Comparing the primary topic assigned to each paper by the Codex AI Agent, quantum machine learning recorded actual use of broad AI in 64/69 papers (92.8\%), exploration in 6/69 (8.7\%), and AI-assisted numerical work in 27/69 (39.1\%). The exploration proportion in quantum computing and algorithms was 82/203 (40.4\%). These comparisons help interpret the differences above: AI can serve as a research method or as a tool for finding constructions, proposing ideas, and developing arguments, with different topics emphasizing different uses.

Topic terms derived from the sources also reflect these paths. Quantum machine learning, quantum neural networks, and reinforcement learning point toward AI methods and associated research problems; LLM-guided searches for error-correcting codes, language-model agents, and quantum circuit discovery direct attention toward how AI assists research. We use these terms to identify cases for close reading, drawing on the Codex AI Agent's synthesis of source content. All use proportions continue to follow the paper-level semantic classifications.

Tool names allow this line of inquiry to be followed further. Among the 1,052 quantum physics papers, 183 explicitly reported actual use of ChatGPT, 145 of Claude, 35 of Codex, 16 of Gemini, and 3 of Copilot. A paper may use multiple tools, so the counts can overlap. These names connect the general category of AI use to identifiable research tools and make it possible to select individual papers to examine the tools' roles in research workflows.

Among the 35 papers explicitly reporting Codex use, 21 also recorded coding assistance, 20 calculation or content checking, 18 mathematical exploration or argument development, and 5 formal proof. These are co-occurrences of tool and use indicators within the same papers, and the uses can overlap. Attributing a specific activity to a particular tool requires consulting the source text. The following two cases illustrate searches for candidate constructions and adaptations of experimental procedures, respectively.

In our paper-level records, Cruz-Benito's study of quantum error-correcting codes is labeled for Claude and Codex use, as well as coding, exploration, and numerical work \cite{ref29}. The study uses LLM-guided program evolution to search a specific family of quantum error-correcting codes, namely weight-five bivariate bicycle codes. Its catalogue contains 1,142 candidate codes, including 1,081 nonbaseline candidates produced by LLM-generated programs. Here, programs provide a route to mathematical constructions: researchers can generate and execute search programs to obtain candidate codes, then examine their structures and properties. The case makes the connection between coding assistance and exploration more concrete.

A second example moves into the laboratory. Hou et al. investigate how a quantum experimental strategy can be transferred from one processor to others. The paper identifies the agent used on the initial processor as Codex, working with Python tools and an instrument interface \cite{ref30}. The strategy was developed on one three-qubit nuclear magnetic resonance processor and then applied sequentially to four others. The agent selected subsequent steps using measurements and quality checks, while operators were responsible for instrument preparation, physical adjustments, and procedural authorization.

Differences encountered during transfer make the agent's role more visible. When a fit used settings carried over from the earlier device, the workflow called for fresh measurements; overlapping spectral lines prompted an adaptation of the analysis method, which was subsequently reused on another processor \cite{ref30}. Our original use classification recorded AI-assisted numerical work and content checking for this paper, but classified mathematical exploration or argument development as negative. This illustrates how exploration in research can occur at different stages: the present mathematical-exploration indicator captures the portion directly involving mathematical content. Adaptation of experimental strategies provides a further research activity worth tracking.

The quantum circuit study by Gu et al., introduced earlier \cite{ref07}, can also be reconsidered in this context. Language models propose candidate circuits, and an independent evaluator verifies and scores them, feeding the results into subsequent search. From error-correcting codes to quantum circuits, these cases suggest a path worth examining: AI proposes candidates that can be implemented and tested, while external procedures provide grounds for selection and revision. This workflow-level clue, drawn from the cases, complements the sample proportions above.

These comparisons give a more concrete account of the research activities underlying the high exploration proportion in quantum physics. Exploration reports are concentrated in primarily theoretical papers; individual cases connect program-based search, candidate constructions, and external checks, while experimental research includes adaptations of procedures in response to evidence. These preliminary observations give new paths for exploration a concrete meaning that can be followed: tools may change how researchers propose, try, and revise ideas. How these attempts accumulate into reliable and meaningful knowledge requires continued examination of research processes.

From aggregate trends and annual and monthly samples to subfields and specific activities, the four stages bring new paths for exploration into focus as an investigable question: which research activities are tools changing, and how do those changes contribute to knowledge? We now place these clues in the context of the issues raised in the Introduction and consider their implications for mathematics and physics research.

\section{Discussion}

\subsection{Exploration is already documented in everyday papers}

In the enlarged October mathematics sample, exploration or argument development accounted for 26.7\% and content checking for 21.2\%. These reports show AI use in activities involving ideas and arguments, as well as in checking calculations or content. Szegedy's jungle and airplane analogy concerns how tools may change the manner and range of exploration \cite{ref13}. The reported uses provide early signs in everyday research that are consistent with such a change. It may first become visible when researchers try an example, search for a relationship, or develop an argument.

Monthly analysis adds a temporal clue: generative AI use rose rapidly in the mathematics samples during the second half of the year, while exploration and checking increased at different times. Kusumegi et al. called for tracking whether new reasoning and research tools alter a mechanism centered on writing \cite{ref15}. The uses observed here speak to that direction of inquiry. Because task indicators cover both conventional and generative AI, specific tools must still be matched to tasks paper by paper to establish the roles of recent generative tools.

\subsection{Differences within and across disciplines}

The exploration proportion in quantum physics was 25.2\%, close to 26.7\% in mathematics overall. Materials science had an exploration proportion of 1.9\% and a numerical-solving and simulation proportion of 28.6\%. Research within one discipline may thus use AI differently, while research across disciplinary boundaries may have similar use proportions. Task-based comparisons reveal variation beneath disciplinary averages.

This finding relates to Gao and Wang's concern with the fit between AI capabilities and scientific tasks \cite{ref14}. For researchers, the relevant question is which step a tool can assist: searching for candidate relationships, developing arguments, or performing numerical calculations. The physics-wide numerical-use proportion was 10.8\%, yet exceeded 30\% in some subfields, illustrating concentrations of use below the disciplinary average. Such differences help identify activities for close reading and comparison, grounding discussions of future opportunities in specific problems.

\subsection{How new opportunities for exploration become cumulative knowledge}

Nee et al. identified anomalous growth in mathematical output and proposed linking AI-use disclosures to specific research tasks \cite{ref16}. Our full-text analysis follows this direction: within recent changes in output, it identifies reports of AI use in everyday exploration, argument development, and checking. This gives the macroscopic growth discussed by Agarwal \cite{ref20} a set of microscopic research activities to investigate. Establishing how tools affect output requires independent records of adoption timing, research processes, and research quality.

For an individual researcher, tools may make an idea easier to try. For the research community, the further questions are which problems receive attention and which methods others build upon. Hao et al. showed that increased impact for individual scientists can coexist with a narrowing of collective research focus \cite{ref31}. Our subfield differences reinforce the value of examining individual opportunities separately from the direction of science as a whole. Whether additional exploration broadens research directions will depend on how researchers choose problems and how communities understand and develop the results.

The mathematics community's concerns about understanding, autonomy, and research value can therefore be examined through specific activities \cite{ref08,ref09,ref10,ref11}. With exploration and checking already visible at substantial levels, attention turns to how researchers select candidate ideas, assess arguments, and produce knowledge that others can build upon. The checking indicator in this study records AI assistance with checking content; human understanding and evaluation of AI suggestions require separate investigation. Following authors' judgments and methodological revisions through these uses could connect tool participation to scientific understanding and research practice.

\section{Conclusion}

Everyday mathematics and physics papers provide early signs consistent with AI opening new paths for mathematical exploration. In the mathematics monthly samples, generative AI use rose from 1.7\% in January to 30.4\% in September. In the enlarged October sample, exploration or argument development and content checking accounted for 26.7\% and 21.2\%, respectively, across conventional and generative AI. Rapid growth in recent tool-use reports, together with substantial documentation of exploratory activities, makes the question of how AI changes researchers' approaches to problems accessible to investigation through everyday research.

These signs also suggest different paths. Quantum physics approached mathematics overall in its exploration proportion; further classification by the research approaches identified by the Codex AI Agent shows that 262 of the 265 positive exploration cases were primarily theoretical papers. Materials research emphasized numerical work, while combinatorics and analysis of partial differential equations also showed different task emphases within mathematics. Similarities across disciplines and differences within them thus connect new opportunities for exploration more closely to research tasks and problem characteristics.

Named tools and individual cases further reveal how these uses operate in practice: researchers search for error-correcting codes through programs, subject candidate quantum circuits to external evaluation, and are beginning to use agents to help adapt experimental procedures in response to measurement evidence. These cases suggest that new opportunities for exploration may emerge through repeated exchanges between candidate ideas and procedures that can be executed and tested. Taken together, our observations give reason to take seriously the possibility that AI is opening new paths for exploration. The uses and research activities identified here provide concrete starting points, making Szegedy's vision of changing forms of exploration a question that can be tested progressively through research processes.

\begin{acknowledgments}

The author thanks OpenAI for providing ChatGPT and Codex, which assisted with discussion of research questions, literature organization, large-scale text processing, statistics, figures, and manuscript preparation. The author also thanks the scientific community for making papers, statistics, and research perspectives public, enabling individual researchers and small teams to undertake studies using these materials. The author is responsible for the research questions, design, methodological choices, interpretation, and final manuscript. Appendix A describes the specific tool uses and checking procedures.

\end{acknowledgments}

\section*{Data and code availability}

arXiv papers and official submission statistics are available from public sources \cite{ref19}. Appendix A describes the sources and sampling rules. Source statistics, aggregate figure and table values, source hashes, and plotting code are retained separately. Paper-level evidence, complete classification records, and lists deduplicated across analytical levels remain to be organized. The existing supporting materials allow the aggregate figures in this paper to be reproduced.

\section*{Author contributions and disclosure of AI use}

Chung-I Chou was responsible for conceptualization, research design and direction, interpretation, and manuscript review. Under the author's direction, ChatGPT and OpenAI Codex assisted with data processing, text classification, reference checking, coding, statistics, vector graphics, and manuscript preparation. Classification used semantic assessment of full texts, as described in Sec. II and Appendix A4.

\appendix

\section{Data sources and sampling methods}

\subsection*{A1. Bibliographic data and disciplinary scope}

Codex retrieved and organized bibliographic records through the arXiv API \cite{ref21}. Records were deduplicated by unique identifier and aggregated by identifier year and month and current primary classification. Long-term analysis uses monthly tables for eight broad disciplinary groups from July 1991 through September 2026, checked against official monthly submission statistics \cite{ref19}. Full-year 2026 counts are extrapolated from cumulative counts through October 15 in proportion to elapsed days.

Full-text samples are assigned to disciplines by primary classification. Mathematics comprises math.*, with math-ph and its alias math.MP assigned to physics. Physics also includes physics.*, astro-ph.*, cond-mat.*, nlin.*, gr-qc, hep-*, nucl-*, and quant-ph. Samples at different analytical levels may overlap and are reported separately.

\subsection*{A2. Annual full-text samples}

For each year from 2017 to 2025 and each discipline, 1,000 papers were selected. A fixed random seed determined the order of annual PDF packages. Identifiers were processed in ascending order within each package, and papers meeting the disciplinary criteria were included when full text was successfully retrieved, until the target sample size was reached.

For 2026, 100 papers per month and discipline were selected during January--September by monthly package sequence and ascending identifier within each package. For October, 100 were selected in ascending order of 2610 identifiers. This gives 1,000 papers per discipline for 2026 and 10,000 annual records per discipline across the decade.

\subsection*{A3. Monthly samples and enlarged October samples}

Monthly analysis covers January--October 2026. For each discipline and identifier month, processing begins with the smallest candidate identifier and proceeds in ascending order to include the first 1,000 distinct papers successfully downloaded. Withdrawn papers, papers without a PDF, and retrieval failures are skipped, with subsequent identifiers processed until the target is reached. Each discipline has 10,000 papers across the ten months. Discipline-level and subfield tables use the same samples.

The enlarged October samples cover 2610 identifiers with first-submission dates through October 15 UTC. Processing begins with the smallest identifier in each discipline and includes successfully retrieved full texts for which classification is completed. The mathematics sample contains 4,448 papers across 30 subfields, and the physics sample contains 5,151 papers across 51 subfields.

\subsection*{A4. Classification and calculation principles}

The study uses 34 indicators that can overlap. The same primary Codex agent carried out two sequential rounds of source-based classification, revisiting and adjudicating disagreements and indeterminate fields. Agents performed paper-level classification and checking; no separate paper-by-paper human classification was conducted. Section II describes the principles of semantic assessment.

Each indicator is recorded as positive (1), negative (0, no identifiable statement establishing the use), or indeterminate (null). Proportions divide positive counts by all papers in the sample, retaining indeterminate cases in the denominator. Uses are classified separately and can overlap within a paper. Figures 10 and 11 include only subfields with at least 50 papers and rank them by decreasing use proportion, limiting the influence of very small samples with high proportions.

\subsection*{A5. Additional classification of quantum physics papers}

The additional analysis covers the 1,052 papers with quant-ph as their primary classification in the enlarged October physics sample. They are linked to the original paper-level records by arXiv identifier, with all PDF SHA256 hashes matching; papers listing quant-ph only as a secondary classification are excluded. Based on source content, the Codex AI Agent assigns 14 topic labels that can overlap and one primary topic. It also classifies the primary research approach according to its assessment of the core contribution: primarily theoretical, primarily numerical or computational, primarily experimental, combined theory and experiment, or review or perspective. Experimental classifications require actual devices or measured data. The primary research approach is recorded separately from whether numerical simulation is used. Agents perform the classification, retaining reading scope, evidence page numbers, and classification explanations; no separate paper-by-paper human validation was conducted.

Cross-analysis retains the original AI-tool and use classifications without reassignment. Primary topics and primary research approaches each form mutually exclusive categories, whereas use labels can overlap. Each proportion uses all papers in the relevant group as its denominator. Topic terms help identify cases and are not the sole basis for establishing actual use. Co-occurrence of a named tool and a use within a paper indicates a paper-level association; descriptions of the activities performed by tools in the cases are checked against the source text.

\end{document}